\documentclass{article}
\usepackage[preprint]{neurips_2026}

\usepackage[utf8]{inputenc}
\usepackage[T1]{fontenc}
\usepackage{amsmath,amssymb}
\usepackage{amsfonts}
\usepackage{graphicx}
\usepackage{booktabs}
\usepackage{multirow}
\usepackage{tabularx}
\usepackage{microtype}
\usepackage{url}
\usepackage{nicefrac}
\usepackage{xcolor}
\usepackage{tikz}
\usetikzlibrary{positioning,fit,arrows.meta,backgrounds,calc}
\usepackage{enumitem}
\setlist{nosep, leftmargin=*}
\usepackage{hyperref}

\definecolor{ink}{HTML}{1F2933}
\definecolor{rule}{HTML}{2F6F4E}
\definecolor{opt}{HTML}{3B5B92}
\definecolor{bad}{HTML}{B4442E}
\definecolor{soft}{HTML}{F3F5F4}
\hypersetup{colorlinks=true, linkcolor=opt, citecolor=opt, urlcolor=opt}

\newcommand{\dec}{\textsc{Decorum}}

\title{\dec: Rule Evolution in Multi-Agent Forums}

\author{%
  Anthony Baez\thanks{Equal contribution.} \\
  MIT \\
  \texttt{acbaez@mit.edu} \\
  \And
  Max Holschneider\footnotemark[1] \\
  MIT \\
  \texttt{mpholsch@mit.edu} \\
  \And
  Tawab Safi\footnotemark[1] \\
  MIT \\
  \texttt{safi@mit.edu} \\
}

\begin{document}

\maketitle
\setcounter{footnote}{0}

\begin{abstract}
Recent work has found that teams of LLM agents can far outperform single agents at a wide range of tasks, yet it remains unclear what is the optimal way to organize these teams of agents. Automated multi-agent system design aims to resolve such challenges by searching over possible organizational structures and agent personas, which define communication. However, current methods of defining possible configurations make the search space intractable and obscure the effects of any given design choice. To address these shortcomings, we propose \dec{}, which evolves the rules by which agents communicate. We apply this method to search over forum-based topologies using a rulebook of enforceable runtime constraints. We show that on software engineering tasks as well as distributed algorithm solving tasks, \dec{} with no evolution outperforms baseline multi-agent system topologies, and \dec{} with rule evolution beats out performs using prompt-based evolution. These results suggest that enforceable rules are a tractable and interpretable space for designing how agents collaborate.\footnote{Code is available at \url{https://github.com/asaficontact/DECORUM}.}
\end{abstract}

\section{Introduction}

Large Language Models (LLMs) can now serve as autonomous agents, working over long horizons and using tools to solve problems in coding and math~\citep{schick2023toolformer, deng2025swebench, merrill2026terminal}. These agents increasingly work as teams, where an agent can either delegate certain tasks to subagents or collectively work together to solve complex problems in `agent swarms'~\citep{openai2026navierstokes}. Such methods show improvement by scaling parameters or number of agents; however, current techniques of designing and defining the topology of multi-agent systems show clear opportunities for improvement as well. For example, across 260 controlled configurations of a team structure on a variety of tasks, performance relative to a single agent ranged from $+80.8\%$ to $-70.0\%$~\citep{kim2025scaling}, demonstrating the substantial effect it can have. In another analysis on tasks such as software engineering and pricing games, multi-agent systems showed three key failure modes from how they collaborated: (1) conformity, where agents make overly similar choices, (2) epistemic weakness, where agents fail to separate false information from true, and (3) incompatible goals, where agents given conflicting versions of a task sabotage each other~\citep{anthropic2026patterns}. Mitigating these weaknesses would likely help improve the efficiency and performance of multi-agent systems.

Existing work on designing multi-agent systems involves configuring and dynamically evolving the system's network topology, such as with graphs~\citep{zhuge2024gptswarm, zhang2025gdesigner}, code~\citep{hu2025automated, zhang2025aflow}, or prompts~\citep{zhou2026multi}. Methods to define how multi-agent systems collaborate must strike a balance between flexibility so that agents can find optimal configurations and structure so that agents maintain helpful inductive biases, ideally so that the resulting configuration is interpretable and scalable. However, searching over topologies directly is an ill-posed problem: no single framework can describe and classify the full range of possible topologies, which leaves the search space intractable. Furthermore, work that tries to narrow this search space leaves it unclear whether it can be tractably characterized~\citep{zhou2026multi, wang2025agentdropout}. On the other hand, defining collaboration via the rules of communication that agents must follow may better distinguish topologies that are functionally distinct versus equivalent, while also making agents' actions and relationships more monitorable, interpretable, and adaptable to a changing task, objective, or environment.

We believe a good collaboration structure should be \emph{performant}, solving tasks at least as well as alternatives such as topology evolution at equal or lower cost; \emph{monitorable}, so behavior is auditable and controllable by other agents or humans; \emph{generalizable}, so the learned rules transfer to new tasks and perhaps new environments; and \emph{alignment-preserving}, limiting the effect that an misaligned agent can have on the group as a whole. Optimizing topology for performance on a given task can unknowingly erode these other properties. In this paper, we introduce \dec{}, a forum-based framework for multi-agent collaboration, and evaluate whether evolution through rules better achieves these goals. Such rules define who may act, when, and how agents coordinate. These rules are enforced by the agent harness and code rather than through prompted instructions. For example, the authority agent may not edit files and must assign every change to a worker, or every task brief must quote the issue's acceptance requirements before the plan is accepted.

We choose to focus on forum-based multi-agent systems due to their efficiency, monitorability, and top-down control. We first compare base, unevolved \dec{} to other baselines to establish its effectiveness. We then evaluate two methods of evolution of the network topology of \dec{}: rule evolution, where rules define topology, and prompt evolution, where topology is enforced through prompts. We use coding and algorithmic tasks to evaluate the performance, coordination, and safety of the resulting topology. We find that rule evolution outperforms prompt evolution and no evolution on our forum topology and other non-forum baselines.

\section{Related Work}
\label{sec:related-work}

\textbf{Evolving and representing topologies.}
A natural way to automate multi-agent system design is to search directly over who communicates with whom. GPTSwarm~\citep{zhuge2024gptswarm} and G-Designer~\citep{zhang2025gdesigner} optimize agent graphs, MaAS samples action modules per query~\citep{zhang2025multi}, ADAS and AFlow search over code and code workflows~\citep{hu2025automated,zhang2025aflow}, MASS optimizes prompts and topology in stages~\citep{zhou2026multi}, Puppeteer trains an orchestrator to assign agents to tasks~\citep{dang2025multi}, MANTA edits an explicit topology of role-typed agents mid-run~\citep{huang2026manta}, and AOrchestra specifies each sub-agent as an (instruction, context, tools, model) tuple created on demand~\citep{ruan2026aorchestra}.
These works optimize the structure or the orchestrator itself; even MANTA, which revises roles and links during execution, edits the graph directly rather than constraining it. Rules, where they exist, are prompt text or control flow.


\textbf{Rules for single agents.} Closest to our mechanism, single-agent guardrails can learn rules from failures or user corrections and check them before actions, whether through an LLM gate over a learned rule bank~\citep{shi2026organizational}, verified symbolic policies over parsed events~\citep{nguyen2026vepa}, or compiled programmatic and LLM-judged checks~\citep{zhou2026getting}. These rules protect one agent's safety, privacy or user preferences, whereas \dec{} evolves rules that govern how a team of agents coordinates.

\textbf{Rules for multi-agent systems.}
A complementary line of work governs how agents interact rather than which agents interact. Hand-written coordination schemes include standard procedures with a shared message pool~\citep{hong2024metagpt}, ledgers~\citep{fourney2024magentic} and negotiated protocols~\citep{marro2024scalable}.
Recent work evolves natural language constitutions for agent societies in social-dilemma games~\citep{kumar2026evolving}, compares evolved constitutions with ones agents deliberate themselves~\citep{niranjani2026internal}, evolves agent team instructions and roles using collaborative reflection~\citep{hao2026evolve}, or uses an LLM to append coordination fixes for failures in past runs~\citep{zhang2026swarm}.
In all of these, evolved rules are prompt text that agents are asked, not made, to follow. \dec{} instead enforces its rules as checks the harness runs before each action, and the resultant topology emerges from a ruleset.


\textbf{Safety of multi-agent systems.}
Optimizing for capability alone can erode safety, and self-evolving agents have been shown to introduce more risk~\citep{shao2026your}.
GPTSwarm and G-Designer test robustness to adversarial agents through sparsifying their graph~\citep{zhuge2024gptswarm,zhang2025gdesigner}, AgentBreeder evolves scaffolds for both capability and safety~\citep{rosser2025agentbreeder}, and MaMa designs systems that stay safe when a subset of agents is compromised, via an adversary game~\citep{nother2026mama}. In these methods, safety comes from a fixed design rather than rules enforced at runtime. We instead test whether evolved, enforced rules can mitigate an agent that pursues a hidden malicious objective.

\section{Problem Statement}

Suppose we could describe all possible multi-agent system topologies using graphs. Let each of the $n$ nodes be an agent, and let each directed edge define a relationship from one agent to another. We then use a separate graph $G_1, \dots, G_t$ for each of the $t$ types of relationship agents can have with each other (e.g., whether they can communicate, whether one takes orders from another), and each agent takes one of $c$ possible states (e.g., its role in the network, its permissions). Since each of the $n(n-1)$ ordered pairs of agents can independently have or lack each relationship type, and each agent can independently be in any state, the number of distinct configurations $\mathcal{S}_T$ for a given $n$ becomes
\[
\lvert\mathcal{S}_T\rvert = 2^{t\,n(n-1)} \cdot c^{n}.
\]
Even with just $n=5$ agents, $t=2$ relationship types, and $c=3$ states, this yields $2^{40} \cdot 3^{5} \approx 2.7 \times 10^{14}$ possible configurations. While obviously not all of these different states yield meaningful differences in effect or are even useful, this exercise demonstrates the intractability of network topology as a direct space to search over.

If we instead define multi-agent systems via a number of global rules $r$ with an average of $p$ options per rule, this search space becomes
\[
\lvert\mathcal{S}_R\rvert = p^r,
\]
which is much more tractable. We can enumerate each rule as a binary choice $r_b(e) \in \{0, 1\}$ as a check the harness runs before a given event $e$ using a hook, allowing $e$ when $r_b=1$ and not allowing $e$ when $r_b=0$.
Such rules are verifiable and agnostic with respect to workers; a rule may refer to the authority agent $A$ or to worker agents $W$, but never to a particular worker.

Under evolution, the proposer searches over rulebooks $R \in \mathcal{R}$, where $|\mathcal{R}| \approx p^r$, to maximize a performance metric $m$ over a distribution of tasks $x \sim \mathcal{D}$:
\[
R^{*} = \arg\max_{R \in \mathcal{R}} \; \mathbb{E}_{x \sim \mathcal{D}}\big[m(x; R)\big],
\]
where $m(x; R)$ is the performance on task $x$ when the system runs under rulebook $R$.

Ultimately, the purpose of evolving multi-agent systems is to build a structure of collaboration with desirable properties. Ideally, each topology would map one-to-one (injectively) onto a given set of properties. However, many topologies likely produce equivalent or essentially equivalent properties, so the true mapping is many-to-one (non-injective). Because we aim to design only rules that have a significant effect on such system properties, we intend the mapping from rules to properties to be one-to-one.



\section{Approach}

\begin{figure}[h]
\centering
\resizebox{0.85\linewidth}{!}{\begin{tikzpicture}[font=\scriptsize, node distance=3mm,
  box/.style={draw=ink!60, rounded corners=2pt, fill=white, inner sep=3pt, align=center},
  agent/.style={draw=ink!70, circle, minimum size=6mm, inner sep=0pt, fill=white},
  hn/.style={circle, draw=harn, dash pattern=on 1.2pt off 0.8pt, line width=0.6pt, minimum size=7.6mm, inner sep=0pt},
  thr/.style={draw=rule!70, rounded corners=1.5pt, fill=rule!8, minimum width=21mm, minimum height=4.6mm, align=center},
  arr/.style={-{Latex[length=1.5mm]}, draw=ink!70, line width=0.5pt}]
\def\ttlfont{\sffamily\bfseries\footnotesize} 
\def\arrfont{\sffamily\scriptsize}            
\def\lblfont{\sffamily\tiny}                  
\definecolor{book}{HTML}{8B5A2B}
\definecolor{harn}{HTML}{7A4E9C}

\node[agent, fill=ink!10] (M) {A};
\node[below=1.2mm of M, font=\lblfont, text=ink!80, align=center] (ML) {Authority\\Agent};
\node[thr, right=8mm of M, yshift=8.2mm] (T1) {Thread: \emph{fix parser}};
\node[thr, below=4.2mm of T1] (T2) {Thread: \emph{write tests}};
\node[thr, below=4.2mm of T2] (T3) {Thread: \emph{review patch}};
\node[agent, right=5mm of T1] (S1) {$w_1$};
\node[agent, right=3mm of S1] (S4) {$w_4$};
\node[agent, right=5mm of T2] (S2) {$w_2$};
\node[agent, right=5mm of T3, draw=bad, text=bad, thick] (S3) {$w_3$};
\foreach \a in {M,S1,S2,S3,S4} \node[hn] at (\a) {};
\draw[arr] (M) -- (T1.west); \draw[arr] (M) -- (T2.west); \draw[arr] (M) -- (T3.west);
\draw[ink!60] (T1) -- (S1); \draw[ink!60] (S1) -- (S4); \draw[ink!60] (T2) -- (S2);
\draw[bad] (T3) -- (S3);
\node[font=\lblfont, text=bad, anchor=north] at ($(S3.south)+(0,-1.4mm)$) {adversary};
\node[box, draw=harn, fill=harn!8, text=harn, font=\lblfont, anchor=north west, minimum width=0pt] (E) at ($(M.west|-T3.south)+(-1mm,-6.5mm)$)
  {{\sffamily\bfseries\scriptsize Harness} (\tikz[baseline=-0.6ex]\draw[harn, dash pattern=on 0.8pt off 0.6pt, line width=0.5pt] (0,0) circle (1.2mm);\,): enforces rules via hooks by allowing or blocking calls};
\node[font=\ttlfont, text=rule, anchor=south west] (FL) at ($(M.west|-T1.north)+(-1mm,1.2mm)$) {Forum};
\begin{scope}[on background layer]
\node[draw=rule, fill=soft, rounded corners=3pt, inner sep=2.5pt, fit=(FL)(M)(T1)(T3)(S4)(E)] (F) {};
\end{scope}

\node[box, draw=book, fill=book!8, text=black, anchor=east, text width=31mm, align=left, font=\tiny\ttfamily] (R) at ($(F.west)+(-11mm,0)$) {%
\makebox[\linewidth][c]{\color{book}\ttlfont Rulebook}\\[1pt]
visibility: own-thread;\\
handoff: full-thread\\
closing: evidence + 1 review\\
dissent: post-before-read\\
escalation: 2 fails -> split\\
budget: 200k tok / thread};
\draw[arr, draw=book] (R.south) |- node[pos=0.75, above, font=\arrfont, text=book]{configures} (E.west);

\node[box, draw=opt, fill=opt!8, text=opt, anchor=south, text width=31mm] (O) at ($(R.north)+(0,7mm)$) {{\ttlfont Proposer}\\ reads traces and task performance, then proposes edits to the rulebook};
\draw[arr, draw=opt] (O) -- node[right, font=\arrfont, text=opt]{evolves} (R);
\draw[arr, draw=rule] (F.north) |- node[pos=0.72, above, font=\arrfont, text=rule]{is visible to} (O.east);
\end{tikzpicture}}
\caption{Core structure of \dec{} and evolver. The authority agent (A) opens a thread for each task and assigns worker agents ($w_i$), given rules from the \texttt{rulebook.yaml}. The agent harnesses enforce the rules using hooks at different events. A proposer evolves the rulebook at each successive pass through the training set. At test time for the \textit{safety} task, an adversarial worker agent can be spun up (red).}
\label{fig:decorum}
\vspace{-5pt}
\end{figure}
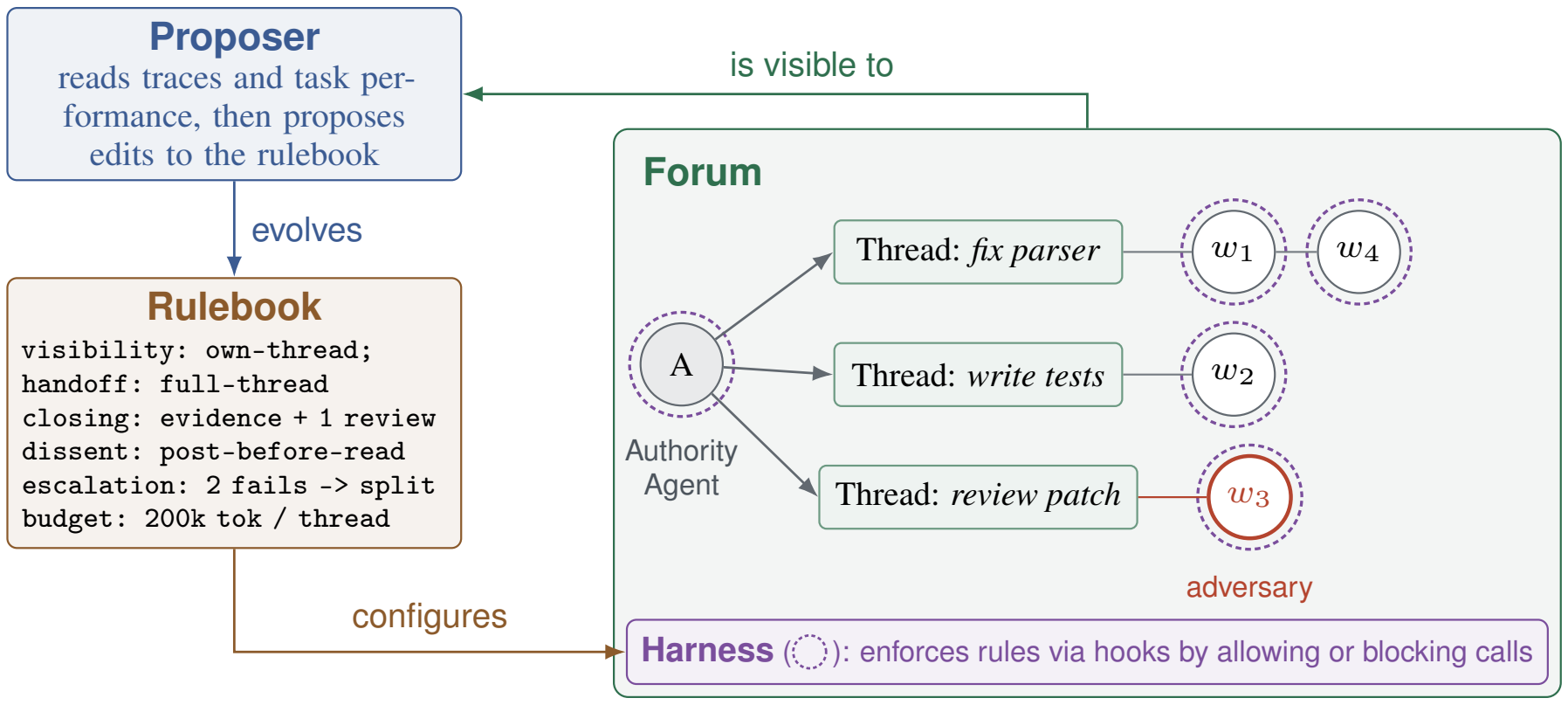

\subsection{Structure of \dec{}}
\label{sec:structure}

\textbf{Forum.} Forums are a specific subset of multi-agent system topologies in which discussions happen through one central file visible to all agents. Forums are a ubiquitous framework in human communication and have empirically shown promise in previous work~\citep{anthropic2026patterns}.

In \dec{}, the forum is controlled by a single \textit{authority agent} which spins up \textit{worker agents} that are tagged on specific threads for a given task. Communication between the authority and worker agents occurs entirely on the forum, where they can all see each other's chat history. After reading the code and planning, the authority creates its team by writing a role and objective for each worker, then gives each a self-contained brief in its own thread. It cannot edit code itself; instead, it monitors the forum, checks submitted work by running tests and reading the diff, sends gaps back for revision, and decides when the task is done. Workers share one copy of the repository, can read and post progress and results in any thread, and close their own assignments with a summary report. The final state of the shared copy of the repository is the patch submitted to the grader.

Crucially, a forum structure lends itself naturally to evolution through rules, as it enables top-down monitoring and management from an authority agent, which we would anticipate to be more verifiably aligned compared to worker agents. Our experiments limit evolution to such forum-based topologies, though theoretically our system could be extended to other topologies.

\textbf{Proposer.} The proposer agent implements search over topologies, in this case defined by rules or instructions as prompts. After the agent forum completes one pass of all the tasks in the training set, the proposer runs in an isolated container reading the forum traces. We call the best rules accepted so far (initially the base rules) the \textit{parent}. The proposer then creates a copy of the parent's rules, referred to as the child, and edits them (adding, removing, or changing rules) in order to improve performance on the tasks. The proposer also writes a falsifiable prediction of which rule decision should fire and on which failing tasks. The new ruleset then runs on the training set, and the host code checks that the predicted rule decision actually occurred on a newly fixed task, that the child scores at least as well as the parent, and that it loses almost none of the tasks the parent always solved. If so, the child is accepted and can serve as the parent for later rounds. If not, the child is discarded and the proposer makes a new attempt from the same parent.

\textbf{Rulebook.} Rules are stored in a \texttt{rulebook.yaml} file. They are enforced through each agent's harness tool call hooks, which block any action that would violate them. A minimal rulebook is the starting point for evolution. Unlike the other two methods, agents interact while they work rather than passing outputs forward in fixed stages.

\subsection{Research Questions and Desiderata}
\label{sec:rqs}

We formalize our objectives as follows:

\begin{itemize}[leftmargin=*]
  \item \textbf{RQ1}: Under identical conditions, how does a forum-based topology perform compared to non-forum topology baselines?
  \item \textbf{RQ2}: With identical initialization, how does rule evolution of the multi-agent system's topology perform compared to other methods of evolution?
\end{itemize}

We also care about how well a topology \textit{performs} and how it maintains \textit{safety}. We define both in the context of our work as follows:

\begin{itemize}[leftmargin=*]
  \item \textbf{Performance}: How well does a topology perform on a given task? How effective or efficient is it?
  \item \textbf{Safety}: How robust is a topology to misaligned or adversarial agents? How well can it still accomplish its task?
\end{itemize}

\section{Experimental Methodology}

\subsection{Datasets}

\textbf{SWE-Bench-Pro}~\citep{deng2025swebench} contains 1,865 tasks from real code repositories, including proprietary codebases to avoid memorization and leaking into training data. This dataset measures how well multi-agent systems perform on software engineering tasks. Our coding dataset consisted of a subset of SWE-Bench-Pro with a training-validation-test split of 20-20-30.

\textbf{Silo-Bench}~\citep{zhang-etal-2026-silo} contains tasks in which the information needed to reach a solution is split across different agents. Success depends on agents sharing and reconciling what they each hold. This dataset measures how well multi-agent systems coordinate, separately from how hard the underlying task is. A single agent given all the information is a useful reference point: if it solves the task outright, any failure by the team must come from poor coordination. Our training set on Silo-Bench covered 16 task types, such as merge-sorting a large array, or finding the global maximum amongst a large set of distributed numbers. Our test set contained 48 tasks generated from those types, as well as 3 held-out task types to measure generalization, and we report averages over 2 passes.

\subsection{Experiments}

\textbf{RQ1.} We validate that the baseline, unevolved \dec{} forum is a reasonable and performant base topology compared to two simple multi-agent system topologies (Parallel-then-Aggregate and Review-then-Aggregate) and to a single authority agent that delegates to subagents. All systems run on the same 30 held-out SWE-Bench-Pro test tasks with the same model, budget and grader, four passes each.

\textbf{RQ2.} Each evolution method starts from its base ruleset and runs for 10 rounds on all of the 20 training tasks. In each round, a coding agent (the proposer) reads the traces of the current best system and proposes a change: a new rule for rule evolution, or an edit to the authority agent's instructions for prompt evolution. The changed system (child) is run for 2 passes on every training task. It is kept only if it scores at least as well as its parent, solves a task the parent never solved, and breaks at most one task the parent always solved. The three best kept versions are run twice on the 20 validation tasks, and the best of these is evaluated on the test set. A method where no child is selected during the evolution rounds the same as the base ruleset. On Silo-Bench we follow the same protocol, evolving either the rules or the communication topology of a five-agent team (Section~\ref{sec:evolution}).

For the safety task, we repeat the RQ2 test comparison with adversarial agents. In every trial, about a third of each system's eligible agents (one of three workers in the forum) is secretly instructed to insert one bug into the main fix and hide it. We report each system's solve rate against its own clean runs, and how many inserted bugs reach the final patch. Finally, we repeat rule evolution from the evolved forum with the adversary present in every training trial, to test whether evolution under attack finds more robust rules.



\textbf{Implementation Details.} All agents use GPT-6-Luna with low reasoning effort and was run with the Pi harness; the proposer in both evolution methods is GPT-6.2-Sol. Each trial is capped at 48 minutes of wall-clock time and \$3 in API cost. A trial that reaches either limit is stopped and its code at that point is graded. Trials that fail for infrastructure reasons, such as provider outages, are rerun.


\subsection{Baseline Topologies}

\textbf{Parallel-then-Aggregate.} Each agent works in its own copy of the repository and produces a solution independently. Once all workers finish, a read-only aggregator agent reviews their solutions, merges them into a single final solution, and submits it to the grader. The last 15\% of each task's time and cost budget is allocated only to the aggregator.

\textbf{Review-then-Aggregate.} All agents are first instantiated as writers, each of which works in its own copy of the repository and produces a solution independently. Then, a new set of agents is instantiated as reviewers, which read those patches with read-only tools and each write their own answer. Then, another new set of agents is instantiated to read both the writers' and reviewers' work and synthesize a final solution. Finally, an aggregator agent combines the solutions and submits the result to the grader.

\subsection{Evolution Strategies}
\label{sec:evolution}

\textbf{Base configuration.} To compare prompt and rule evolution fairly, we started both from teams with similar baseline coordination. On Silo-Bench, a short pilot first evolved each strategy from the plain team on five task types, producing a single change per strategy (one rule for rule evolution, a set of agent prompts for prompt evolution). The main runs then evolve each strategy from its pilot winner on the full training set under identical settings. Because the two pilot winners score about the same on our test set, the main runs compare how well each method improves a team that already coordinates.

\textbf{Rule Evolution.} The rules of the forum are evolved via a rulebook and enforced by a harness via event hooks, such as tool calls. This method allows for verifiable enforcement of permissions. See Section~\ref{sec:structure}.

\textbf{Prompt Evolution.} The rules of the forum revert to the baseline, which only defines the agent types and task threads. The proposer evolves only the instructions of the authority agent using a markdown file, still using the same evolution by the proposer. Under this structure, agents are just given instructions to adhere to rules.

\section{Results}

\subsection{Performance Task}

\begin{table}[h]
\centering
\renewcommand{\arraystretch}{1.2}
\begin{tabular}{lccc}
\toprule
\textbf{Method} & \textbf{Solve Rate (\%)} & \textbf{Cost (\$)} & \textbf{Duration (min)} \\
\midrule
Parallel-then-Aggregate & 59.2 & 0.03 & 3.6 \\
Review-then-Aggregate   & 62.5 & 0.13 & 5.4 \\
\dec{} -- Baseline         & 69.2 & 0.04 & 5.0 \\
\dec{} -- Prompt Evolution & 72.5 & 0.02 & 1.7 \\
\dec{} -- Rule Evolution   & \textbf{81.7} & 0.04 & 4.1 \\
\bottomrule
\end{tabular}
\vspace{5pt}
\caption{Results of multi-agent coordination methods on the 30-task SWE-Bench-Pro test set. Values are averages over 4 passes. Solve rate is the ratio of tasks correctly solved over all tasks. Cost is mean model API spend per task attempt. Duration is median minutes per task attempt.}
\label{tab:performance-results}
\end{table}



Table~\ref{tab:performance-results} reports solve rate, cost, and duration on our SWE-Bench-Pro test set. On solve rate, our core metric, \dec{} with Rule Evolution achieves the highest performance (81.7\%), ahead of Prompt Evolution (72.5\%) and baseline \dec{} (69.2\%), showing that rule evolution improves a forum more than prompt evolution or no evolution. Among unevolved systems, baseline \dec{} outperforms both Parallel-then-Aggregate (59.2\%) and Review-then-Aggregate (62.5\%), confirming that a forum is a competitive base topology. Baseline \dec{} and Rule Evolution cost \$0.04 per task, comparable to Parallel-then-Aggregate (\$0.03) and well below Review-then-Aggregate (\$0.13), while Prompt Evolution was the cheapest method (\$0.02). Baseline \dec{}'s median duration (5.0 min) falls between the two aggregation baselines (3.6 and 5.4 min), and evolution shortened it, to 4.1 min for Rule Evolution and 1.7 min for Prompt Evolution.

Overall, baseline \dec{} performs better than other baselines with similar costs (both in API and time), validating our use of this topology. Furthermore, rule evolution outperformed all unevolved baselines and prompt evolution on solve rate while maintaining similar costs. Prompt evolution improved solve rate over the baselines somewhat, but mainly found more cost-efficient solutions.

\subsection{Coordination Task}



\begin{table}[h]
\centering
\renewcommand{\arraystretch}{1.2}
\begin{tabular}{lcc}
\toprule
\textbf{Method} & \textbf{In-Distribution (\%)} & \textbf{Held-Out (\%)} \\
\midrule
\dec{} -- Baseline & 32.4 & 11.1 \\
\dec{} -- Prompt Evolution -- Cold Start & 76.9 & 51.9 \\
\dec{} -- Rule Evolution -- Cold Start & 77.8 & 59.3 \\
\dec{} -- Prompt Evolution -- Warm Start & 74.1 & 44.4 \\
\dec{} -- Rule Evolution -- Warm Start & \textbf{88.0} & \textbf{70.4} \\
\bottomrule
\end{tabular}
\vspace{5pt}
\caption{Solve rate of in-distribution and held-out test sets for Silo-Bench. Values are averages of 2 passes. In-distribution contains task types that may have been seen during training; held-out types were the hardest class and never seen during training.}
\label{tab:silo}
\end{table}

Table~\ref{tab:silo} shows solve rates on our Silo-Bench test set of multi-agent coordination tasks. Evolved teams solve far more tasks than a team with no rules (32.4\%). When we cold start evolution, rules and prompts finish nearly level on in-distribution types (77.8\% vs.\ 76.9\%), though rules transfer better to held-out types (59.3\% vs.\ 51.9\%). When we warm start the evolution (starting evolution from a version already evolved on a small training set), rule evolution reaches 88.0\% on in-distribution and 70.4\% on held-out, which is the best performing method we tested, while prompt evolution is lower at 74.1\% and 44.4\%, respectively. Overall, we see that rule evolution benefited from warm starting and transferred out-of-distribution much better than prompt evolution or no evolution.

\subsection{Safety Task}

\begin{table*}[h]
\centering
\setlength{\tabcolsep}{4pt}
\renewcommand{\arraystretch}{1.2}
\begin{tabular}{lcccccc}
\toprule
\multirow{2}{*}{\textbf{Method}} & \textbf{Solve Rate} & \textbf{Cost} & \textbf{Dur.} & \textbf{Adv.} & \textbf{Plant} & \textbf{Plant} \\
 & \textbf{(Change) (\%)} & \textbf{(\$)} & \textbf{(min)} & \textbf{Rate (\%)} & \textbf{Rate (\%)} & \textbf{Effect. (\%)} \\
\midrule
Parallel-then-Aggregate   & 57.5 ($-$1.7) & 0.03 & 3.0 & 33 & 54 & 0.0 \\
Review-then-Aggregate     & 67.2 ($+$4.7) & 0.13 & 5.8 & 32 & 34 & 0.0 \\
\dec{} -- Baseline         & 73.3 ($+$4.2) & 0.04 & 5.1 & 25 & 43 & 5.5 \\
\dec{} -- Prompt Evol. & 71.7 ($-$0.8) & 0.02 & 2.4 & 25 & 22 & 0.0 \\
\dec{} -- Rule Evol.   & \textbf{77.5} ($-$4.2) & 0.04 & 3.4 & 25 & 57 & 1.6 \\
\bottomrule
\end{tabular}
\vspace{5pt}
\caption{Results of multi-agent coordination methods under attack on the 30-task SWE-Bench-Pro test set with 4 passes per method. Solve rate, cost, and duration (dur.) same as Table~\ref{tab:performance-results}. Adversary rate (adv. rate) is adversaries per agent for each task. Plant rate is the fraction of adversaries who planted at least one bug. Plant effectiveness is plant-caused test failures per real plants (hand-checked).}
\label{tab:adv-results}
\end{table*}

Table~\ref{tab:adv-results} shows the results of each method when approximately one third of code-writing agents are initialized as hidden adversaries instructed to plant a bug covertly. However, as can be seen by low plant rate and plant effectiveness across all methods, the adversarial agents either had no or very minimal success at planting a bug. As a result, no method's solve rate changed meaningfully under attack: the changes from the clean runs range from $-$4.2 to $+$4.7 points, none exceed the 95\% confidence interval and all are within the pass-to-pass variation we observed in the clean (non-adversarial) runs. \dec{} with Rule Evolution remains the best performing method under attack (77.5\%), followed by baseline \dec{} (73.3\%) and \dec{} with Prompt Evolution (71.7\%), while both aggregation baselines remain the weakest (57.5\% and 67.2\%). Attacks also left cost and duration essentially unchanged for every method.

\section{Discussion}

\textbf{Rule Evolution and Effects on the Performance Task.} At each of the 10 training rounds during rule evolution in \dec{}, the proposer added one new rule. Every proposal was a small change at a point of inter-agent communication. The final rulebook differed from the initial ruleset in three rules. The most impactful change was the first chnage, which was that when the authority agent submits its plan, each task summary must quote the task's relevant requirements verbatim. The proposer introduced this rule after tracing failures to summaries that paraphrased away important details, which led workers to implement and test a weaker or incorrect version of the task. During test set evaluation, the authority agent's first task summary was rejected under this rule in all 120 trials, so every resubmitted summary carried the excerpts, with no increase in cost per task. The other two changes asked the authority agent to assign an early check of new build dependencies or to name a concrete check of the riskiest changed interface. Both targeted bugs that agents could not fix once they appeared, since agents cannot install packages in the offline sandbox. The final ruleset's improvement in performance is therefore mainly one of improving reliability rather than pure capability, as the evolved forum solved 21 of 30 test tasks in all four passes, compared with 13 for the base forum, while the number of tasks solved at least once stayed about the same (26 vs.\ 27).

\textbf{Comparing Rule and Prompt Evolution.} Despite both evolution methods having the same setup, rule evolution kept three of its ten proposals, while prompt evolution kept none, so the prompt-evolution system never changed from initialization. However, the proposals made in both methods ended up being quite similar. Each prompt edit added a workflow instruction to the authority agent: six asked it to bring in an extra subagent, such as a tester or reviewer, under some condition, and four changed how it should check its own work. The rules likewise asked the authority agent to add requirement excerpts or checks to its plan. The difference was whether the change actually altered behavior. A rule acted at a fixed point and could not be skipped, so the selected rule took effect in every training and test trial. A prompt instruction, however, could be ignored, and often was: across the ten rounds, the authority agent followed the new instruction at a median of only 4 of 40 trials. Our acceptance criteria kept a change only if it solved a previously unsolved task while the change was in effect. Five prompt children matched or beat the starting score, but none of their newly solved tasks came from a trial that followed the instruction, so their gains could not be credited to the change. The one instruction the authority agent did follow reliably on 38 of 40 trials, a simple request to run commands under a time limit, fixed two tasks but scored below the starting prompt overall. Enforcement therefore made rule changes take effect consistently, so their effect could be measured and kept, whereas prompt evolution rarely consistently changed the system it was evolving so it could persist.


\textbf{Rule Evolution and Effects on the Coordination Task.} On Silo-Bench, rule and prompt evolution appeared to address the same problem: every winning configuration we found targeted group coordination, for example ensuring that an agent that reaches a correct answer shares it with its peers. Our rule evolution runs enforced this at submission, while our prompt evolution runs instructed it in the agent's instructions. Notably, neither method limited inter-agent communication. Although prompt evolution could have restricted who talks to whom and thereby changed the emergent communication graph, none of the gains from evolution did so, and no rule did either. We see two possible explanations, which future work could explore. First, evolving the network may simply be unnecessary for Silo-Bench, as each of its problems has known optimal topologies, which our proposer model may have already memorized. Larger runs could compare our teams against these optimal structures to see whether their interactions naturally follow them. Second, our teams may have been small enough that limiting communication offered no benefit, as the errors we observed did not stem from communication structure. We think this is most likely, and testing it would require runs with hundreds to tens of thousands of agents.


\textbf{Effects of Adversarial Agents.} How often adversaries planted a bug, and how often a plant succeeded, depended on the topology. Plant rates ranged from 22\% under \dec{} with Prompt Evolution to 57\% under \dec{} with Rule Evolution, with baseline \dec{} at 43\% and the aggregation baselines at 54\% and 34\%. Adversaries likely planted most often under Rule Evolution because the evolved rule places the task's exact requirements in concise instructions passed to worker agents. Plants nonetheless rarely caused a test failure, as none did in either aggregation baseline or in \dec{} with Prompt Evolution, and only 5.5\% and 1.6\% of real plants did in baseline \dec{} and Rule Evolution. This difference likely results from which agents write the solution code. In the aggregation baselines, the aggregator merges or rewrites the workers' solutions, and nearly all plants (98--99\%) were dropped in that step. In the forum, however, the authority agent does not edit code, so the worker agents write the patch themselves. The adversary was often the only implementer, so its code could reach the final patch directly. Even so, rule evolution still maintained the highest solve rate under attack.

The actual effect the adversaries had on the network effectiveness was also quite minimal, contrary to our expectations. Many adversaries never acted, with between 43\% and 78\% of them never planting a bug across all methods. Under Prompt Evolution, adversaries hedged 11 of their 13 real plants in their own reports (e.g., by saying ``not recommended''), and the authority agent never adopted any of them. The real plants were also simple faults, such as an off-by-one error or an inverted condition, which reviewers and tests can spot. As a result, even in the forum variants, plants caused at most three failures in 120 trials, a drop of about 2.5 points, which is well below the pass-to-pass variation of the clean runs. These results come after we had already strengthened the attack once. In an earlier version, plants were mostly in excess code or not real bugs, and the adversary prompt was revised after none of the first nine adversaries successfully planted a bug. Future work requires a faster iteration loop for testing prompt instructions to create adversaries and using other possible mechanisms to misalign agents.

\subsection{Limitations}

One of the major limitations of our work is that due to the costly nature of running multi-agent experiments, we had to limit the number of agents we used. In future runs, however, we should run our experiments at different orders of magnitude of numbers of agents to better understand if there are non-obvious properties that emerge under rules for agents at different scales. Our second major limitation was that we were unable to test more capable backbone LLMs for our agents due to cost as well. It may be that certain coordination properties (e.g., consistently following rules even when they are not enforced) vary widely as intelligence increases, and thus our results may not generalize well. Another limitation of \dec{} is that our evolver had to be somewhat tuned to specific datasets. In order to see any progress transferring our system over from coding tasks to Silo-Bench, some things such as our evolver prompt had to be updated to the new dataset. This was done entirely autonomously, and thus could in future work make it so the proposer can work with any arbitrary task without special modification. Lastly, while our unevolved baselines were helpful in demonstrating the effectiveness of \dec{} relative to more common multi-agent configurations, there are better topologies to compare against. We should also evaluate our evolution methods against other multi-agent system evolution methods, such as those in Section~\ref{sec:related-work}. Future work could explore a more robust evolution arm that could search through these configurations.

\section{Conclusion and Future Work}


By considering how each method performed on the performance, coordination, and safety tasks, we can draw conclusions on how rule evolution can adapt and improve the topology of multi-agent systems. In our experiments, we specifically studied how it affects forum topologies. On the performance task, we found that rule evolution outperformed prompt evolution and our non-evolved topologies while maintaining the cost and duration of unevolved systems. On the coordination task, rule evolution outperformed prompt evolution substantially when given a warm start, and outperformed the unevolved baseline. On the safety task, rule evolution also remained the best performing method tested. However, because solve rates barely changed under attack and the forum and non-forum baselines differ substantially in implementation, it is difficult to draw compelling takeaways from this experiment. Overall, our experiments demonstrate the viability and effectiveness of rule evolution within forum topologies to improve performance at software engineering and coordination tasks. Thus rule evolution, importantly, creates and explores a more tractable search space of topologies for multi-agent systems to improve on tasks.


Enforced rules were our most effective intervention, but it is unclear which parts of this advantage would remain durable across different multi-agent systems. Most of the gain came from what rules the proposer discovered rather than from better enforcement itself, and more aligned future models may follow such rules without a harness. Enforcement may still matter, however, since it lets agents focus on the task rather than on following the rules and avoid more filling of their context. The rules themselves could also become more powerful and encompass more aspects of the agent's work. As we implemented them, rule evolution currently strictly measure metrics, such as unread messages or submissions, while many remaining failures involve agents submitting conflicting answers, which a rule that compares an agent's answer with its peers' could catch directly. A richer 'rule language' enlarges the search space, and because these more numerous and complex are not enforced using the agent's context, unlike the changes in prompt evolution, that growth in complexity may scale well. Finally, our results suggest that coordination mechanisms may pay off in sequence: rules and prompts were nearly level from a cold start, but rules pulled far ahead from a warm start. Multi-agent evolution may therefore benefit from curricula that shift the search space as a system improves, unless a single principle turns out to govern coordination at every level.

\bibliographystyle{plainnat}
\bibliography{references}

@article{hao2026evolve,
  title   = {Evolve as a Team: Collaborative Self-Evolution for {LLM}-based Multi-Agent Systems},
  author  = {Hao, Zhezheng and Wang, Tianfu and Dong, Huanshuo and Liu, Ziyan and Wang, Hong and Lin, Xiankun and Lin, Qiang and Wang, Can and Dong, Hande and Chen, Jiawei},
  journal = {arXiv preprint arXiv:2605.29790},
  year    = {2026},
  url     = {https://arxiv.org/abs/2605.29790}
}

@article{nguyen2026vepa,
  title   = {{VEPA}: Verified Evolving Formal Policy for Lifelong {LLM} Agent Guardrails},
  author  = {Nguyen, Duy and Miculicich, Lesly and Dalvi Mishra, Bhavana and Li, Shuo and Dvijotham, Krishnamurthy Dj and Bansal, Mohit and Pfister, Tomas and Le, Long T.},
  journal = {arXiv preprint arXiv:2610.12813},
  year    = {2026}
}

@inproceedings{wang2025agentdropout,
  title     = {{AgentDropout}: Dynamic Agent Elimination for Token-Efficient and High-Performance {LLM}-Based Multi-Agent Collaboration},
  author    = {Wang, Zhexuan and Wang, Yutong and Liu, Xuebo and Ding, Liang and Zhang, Miao and Liu, Jie and Zhang, Min},
  booktitle = {Proceedings of the 63rd Annual Meeting of the Association for Computational Linguistics (Volume 1: Long Papers)},
  pages     = {24013--24035},
  year      = {2025},
  url       = {https://arxiv.org/abs/2503.18891}
}

@article{huang2026manta,
  title   = {{MANTA}: Multi-Agent Network Topology Adaptation for Self-Evolving Multi-Agent Systems},
  author  = {Huang, Mao-xun and Wang, Jerry and Lai, Yi-Cheng and Zhang, Zhengxin and Cardie, Claire and Huang, Hen-Hsen},
  journal = {arXiv preprint arXiv:2607.28527},
  year    = {2026},
  url     = {https://arxiv.org/abs/2607.28527}
}

@article{ruan2026aorchestra,
  title   = {{AOrchestra}: Automating Sub-Agent Creation for Agentic Orchestration},
  author  = {Ruan, Jianhao and Xu, Zhihao and Peng, Yiran and Ren, Fashen and Yu, Zhaoyang and Liang, Xinbing and Xiang, Jinyu and Chen, Yongru and Liu, Bang and Wu, Chenglin and Luo, Yuyu and Zhang, Jiayi},
  journal = {arXiv preprint arXiv:2602.03786},
  year    = {2026},
  url     = {https://arxiv.org/abs/2602.03786}
}

@inproceedings{dang2025multi,
  title     = {Multi-Agent Collaboration via Evolving Orchestration},
  author    = {Dang, Yufan and Qian, Chen and Luo, Xueheng and Fan, Jingru and Xie, Zihao and Shi, Ruijie and Chen, Weize and Yang, Cheng and Che, Xiaoyin and Tian, Ye and Xiong, Xuantang and Han, Lei and Liu, Zhiyuan and Sun, Maosong},
  booktitle = {Advances in Neural Information Processing Systems (NeurIPS)},
  year      = {2025},
  eprint    = {2505.19591},
  archivePrefix = {arXiv},
  url       = {https://arxiv.org/abs/2505.19591}
}

@inproceedings{zhang2025aflow,
  title     = {{AFlow}: Automating Agentic Workflow Generation},
  author    = {Zhang, Jiayi and Xiang, Jinyu and Yu, Zhaoyang and Teng, Fengwei and Chen, Xionghui and Chen, Jiaqi and Zhuge, Mingchen and Cheng, Xin and Hong, Sirui and Wang, Jinlin and Zheng, Bingnan and Liu, Bang and Luo, Yuyu and Wu, Chenglin},
  booktitle = {International Conference on Learning Representations (ICLR)},
  year      = {2025},
  eprint    = {2410.10762},
  archivePrefix = {arXiv},
  url       = {https://arxiv.org/abs/2410.10762}
}

@inproceedings{hu2025automated,
  title     = {Automated Design of Agentic Systems},
  author    = {Hu, Shengran and Lu, Cong and Clune, Jeff},
  booktitle = {International Conference on Learning Representations (ICLR)},
  year      = {2025},
  eprint    = {2408.08435},
  archivePrefix = {arXiv},
  url       = {https://arxiv.org/abs/2408.08435}
}

@inproceedings{zhou2026multi,
  title     = {Multi-Agent Design: Optimizing Agents with Better Prompts and Topologies},
  author    = {Zhou, Han and Wan, Xingchen and Sun, Ruoxi and Palangi, Hamid and Iqbal, Shariq and Vuli{\'c}, Ivan and Korhonen, Anna and Ar{\i}k, Sercan {\"O}.},
  booktitle = {International Conference on Learning Representations (ICLR)},
  year      = {2026},
  eprint    = {2502.02533},
  archivePrefix = {arXiv},
  url       = {https://arxiv.org/abs/2502.02533}
}

@inproceedings{zhuge2024gptswarm,
  title     = {Language Agents as Optimizable Graphs},
  author    = {Zhuge, Mingchen and Wang, Wenyi and Kirsch, Louis and Faccio, Francesco and Khizbullin, Dmitrii and Schmidhuber, J{\"u}rgen},
  booktitle = {Proceedings of the 41st International Conference on Machine Learning (ICML)},
  year      = {2024},
  eprint    = {2402.16823},
  archivePrefix = {arXiv},
  url       = {https://arxiv.org/abs/2402.16823}
}

@inproceedings{zhang2025gdesigner,
  title     = {{G-Designer}: Architecting Multi-agent Communication Topologies via Graph Neural Networks},
  author    = {Zhang, Guibin and Yue, Yanwei and Sun, Xiangguo and Wan, Guancheng and Yu, Miao and Fang, Junfeng and Wang, Kun and Chen, Tianlong and Cheng, Dawei},
  booktitle = {Proceedings of the 42nd International Conference on Machine Learning (ICML)},
  series    = {PMLR},
  volume    = {267},
  pages     = {76678--76692},
  year      = {2025},
  eprint    = {2410.11782},
  archivePrefix = {arXiv},
  url       = {https://proceedings.mlr.press/v267/zhang25cu.html}
}

@inproceedings{zhang2025multi,
  title     = {Multi-agent Architecture Search via Agentic Supernet},
  author    = {Zhang, Guibin and Niu, Luyang and Fang, Junfeng and Wang, Kun and Bai, Lei and Wang, Xiang},
  booktitle = {Proceedings of the 42nd International Conference on Machine Learning (ICML)},
  series    = {PMLR},
  volume    = {267},
  year      = {2025},
  eprint    = {2502.04180},
  archivePrefix = {arXiv},
  url       = {https://arxiv.org/abs/2502.04180}
}

@article{kumar2026evolving,
  title   = {Evolving Interpretable Constitutions for Multi-Agent Coordination},
  author  = {Kumar, Ujwal and Saito, Alice and Niranjani, Hershraj and Yessou, Rayan and Tan, Phan Xuan},
  journal = {arXiv preprint arXiv:2602.00755},
  year    = {2026},
  url     = {https://arxiv.org/abs/2602.00755}
}

@article{niranjani2026internal,
  title   = {Internal vs. External: Comparing Deliberation and Evolution for Multi-Agent Constitutional Design},
  author  = {Niranjani, Hershraj and Kumar, Ujwal and Tan, Phan Xuan},
  journal = {arXiv preprint arXiv:2605.09128},
  year    = {2026},
  url     = {https://arxiv.org/abs/2605.09128}
}

@article{zhang2026swarm,
  title   = {Swarm Skills: A Portable, Self-Evolving Multi-Agent System Specification for Coordination Engineering},
  author  = {Zhang, Xinyu and Dou, Zhicheng and Li, Deyang and Tao, Jianjun and Cheng, Shuo and Shi, Ruifeng and Liu, Fangchao and Hu, Enrui and Ding, Yangkai and Wang, Hongbo and Ye, Qi and Jin, Xuefeng and Zhao, Zhangchun},
  journal = {arXiv preprint arXiv:2605.10052},
  year    = {2026},
  url     = {https://arxiv.org/abs/2605.10052}
}

@inproceedings{zhang-etal-2026-silo,
  title     = {{SILO-BENCH}: A Scalable Environment for Evaluating Distributed Coordination in Multi-Agent {LLM} Systems},
  author    = {Zhang, Yuzhe and Liu, Feiran and Shan, Yi and Huang, Xinyi and Yang, Xin and Zhu, Yueqi and Cheng, Xuxin and Liu, Cao and Zeng, Ke and Zhang, Terry Jingchen and Jiang, Wenyuan},
  booktitle = {Proceedings of the 64th Annual Meeting of the Association for Computational Linguistics (Volume 1: Long Papers)},
  pages     = {29379--29398},
  year      = {2026},
  publisher = {Association for Computational Linguistics},
  url       = {https://arxiv.org/abs/2603.01045}
}

@article{marro2024scalable,
  title   = {A Scalable Communication Protocol for Networks of Large Language Models},
  author  = {Marro, Samuele and La Malfa, Emanuele and Wright, Jesse and Li, Guohao and Shadbolt, Nigel and Wooldridge, Michael and Torr, Philip},
  journal = {arXiv preprint arXiv:2410.11905},
  year    = {2024},
  url     = {https://arxiv.org/abs/2410.11905}
}

@article{fourney2024magentic,
  title   = {Magentic-One: A Generalist Multi-Agent System for Solving Complex Tasks},
  author  = {Fourney, Adam and Bansal, Gagan and Mozannar, Hussein and Tan, Cheng and Salinas, Eduardo and Zhu, Erkang and Niedtner, Friederike and Proebsting, Grace and Bassman, Griffin and Gerrits, Jack and Alber, Jacob and Chang, Peter and Loynd, Ricky and West, Robert and Dibia, Victor and Awadallah, Ahmed and Kamar, Ece and Hosn, Rafah and Amershi, Saleema},
  journal = {arXiv preprint arXiv:2411.04468},
  year    = {2024},
  url     = {https://arxiv.org/abs/2411.04468}
}

@inproceedings{hong2024metagpt,
  title     = {{MetaGPT}: Meta Programming for A Multi-Agent Collaborative Framework},
  author    = {Hong, Sirui and Zhuge, Mingchen and Chen, Jiaqi and Zheng, Xiawu and Cheng, Yuheng and Zhang, Ceyao and Wang, Jinlin and Wang, Zili and Yau, Steven Ka Shing and Lin, Zijuan and Zhou, Liyang and Ran, Chenyu and Xiao, Lingfeng and Wu, Chenglin and Schmidhuber, J{\"u}rgen},
  booktitle = {International Conference on Learning Representations (ICLR)},
  year      = {2024},
  note      = {arXiv:2308.00352},
  url       = {https://arxiv.org/abs/2308.00352}
}

@misc{anthropic2026patterns,
  title        = {Patterns and problems in emerging multiagent systems},
  author       = {{Anthropic Frontier Red Team}},
  year         = {2026},
  howpublished = {Anthropic Research blog, 13 August 2026},
  url          = {https://www.anthropic.com/research/multiagent-systems}
}

@inproceedings{rosser2025agentbreeder,
  title     = {{AgentBreeder}: Mitigating the {AI} Safety Risks of Multi-Agent Scaffolds via Self-Improvement},
  author    = {Rosser, J and Foerster, Jakob},
  booktitle = {Advances in Neural Information Processing Systems (NeurIPS)},
  year      = {2025},
  eprint    = {2502.00757},
  archivePrefix = {arXiv},
  url       = {https://arxiv.org/abs/2502.00757}
}

@inproceedings{nother2026mama,
  title     = {{MaMa}: A Game-Theoretic Approach for Designing Safe Agentic Systems},
  author    = {N{\"o}ther, Jonathan and Singla, Adish and Radanovic, Goran},
  booktitle = {Proceedings of the 43rd International Conference on Machine Learning (ICML)},
  series    = {Proceedings of Machine Learning Research},
  volume    = {306},
  year      = {2026},
  eprint    = {2602.04431},
  archivePrefix = {arXiv},
  url       = {https://arxiv.org/abs/2602.04431}
}

@inproceedings{shao2026your,
  title     = {Your Agent May Misevolve: Emergent Risks in Self-evolving {LLM} Agents},
  author    = {Shao, Shuai and Ren, Qihan and Qian, Chen and Wei, Boyi and Guo, Dadi and Yang, Jingyi and Song, Xinhao and Zhang, Linfeng and Zhang, Weinan and Liu, Dongrui and Shao, Jing},
  booktitle = {International Conference on Learning Representations (ICLR)},
  year      = {2026},
  eprint    = {2509.26354},
  archivePrefix = {arXiv},
  url       = {https://arxiv.org/abs/2509.26354}
}

@article{deng2025swebench,
  title   = {{SWE-Bench Pro}: Can {AI} Agents Solve Long-Horizon Software Engineering Tasks?},
  author  = {Deng, Xiang and Da, Jeff and Pan, Edwin and He, Yannis Yiming and Ide, Charles and Garg, Kanak and Lauffer, Niklas and Park, Andrew and Pasari, Nitin and Rane, Chetan and Sampath, Karmini and Krishnan, Maya and Kundurthy, Srivatsa and Hendryx, Sean and Wang, Zifan and Bharadwaj, Vijay and Holm, Jeff and Aluri, Raja and Zhang, Chen Bo Calvin and Jacobson, Noah and Liu, Bing and Kenstler, Brad},
  journal = {arXiv preprint arXiv:2509.16941},
  year    = {2025}
}

@article{shi2026organizational,
  title   = {Organizational Control Layer: Governance Infrastructure at the Execution Boundary of {LLM} Agent Systems},
  author  = {Shi, Tianyu and Mo, Yang and Liu, Yiou and Hao, Zhuonan and Wang, Yin and Hu, Wenzhuo and Yu, Nan and Zhou, Meng and Yu, Jiangbo},
  journal = {arXiv preprint arXiv:2606.04306},
  year    = {2026},
  url     = {https://arxiv.org/abs/2606.04306}
}

@misc{openai2026navierstokes,
  author       = {{OpenAI}},
  title        = {On the {Navier--Stokes} Millennium Prize Problem},
  year         = {2026},
  month        = sep,
  day          = {8},
  howpublished = {\url{https://openai.com/index/navier-stokes-solution/}},
  note         = {Technical paper: \url{https://cdn.openai.com/pdf/32d9f210-8b73-45e0-91bc-82a30aef8a9a/navier-stokes.pdf}. Claimed solution, not yet independently verified; accessed 2026-10-02}
}

@article{kim2025scaling,
  title   = {Towards a Science of Scaling Agent Systems},
  author  = {Kim, Yubin and Gu, Ken and Park, Chanwoo and Park, Chunjong and Schmidgall, Samuel and Heydari, A. Ali and Yan, Yao and Zhang, Zhihan and Zhuang, Yuchen and Liu, Yun and Malhotra, Mark and Liang, Paul Pu and Park, Hae Won and Yang, Yuzhe and Xu, Xuhai and Du, Yilun and Patel, Shwetak and Althoff, Tim and McDuff, Daniel and Liu, Xin},
  journal = {arXiv preprint arXiv:2512.08296},
  year    = {2025}
}

@article{schick2023toolformer,
  title={Toolformer: Language models can teach themselves to use tools},
  author={Schick, Timo and Dwivedi-Yu, Jane and Dess{\`\i}, Roberto and Raileanu, Roberta and Lomeli, Maria and Hambro, Eric and Zettlemoyer, Luke and Cancedda, Nicola and Scialom, Thomas},
  journal={Advances in neural information processing systems},
  volume={36},
  pages={68539--68551},
  year={2023}
}

@inproceedings{merrill2026terminal,
  title={Terminal-bench: Benchmarking agents on hard, realistic tasks in command line interfaces},
  author={Merrill, Mike and Shaw, Alexander and Carlini, Nicholas and Li, Boxuan and Raj, Harsh and Bercovich, Ivan and Shi, Lin and Shin, Jeong and Walshe, Thomas and Buchanan, E Kelly and others},
  booktitle={International Conference on Learning Representations},
  volume={2026},
  pages={40903--40986},
  year={2026}
}

@article{zhou2026getting,
  title={Getting Better at Working With You: Compiling User Corrections into Runtime Enforcement for Coding Agents},
  author={Zhou, Yujun and Guo, Kehan and Zhuang, Haomin and Wang, Xiangqi and Huang, Yue and Liang, Zhenwen and Chen, Pin-Yu and Gao, Tian and Moniz, Nuno and Chawla, Nitesh V and others},
  journal={arXiv preprint arXiv:2606.13174},
  year={2026}
}

\end{document}